\documentclass[journal]{IEEEtran} 
\IEEEoverridecommandlockouts
\usepackage{amsmath,graphicx, amsfonts, dsfont, stmaryrd, svg, url, amssymb}
\usepackage[bookmarks,colorlinks]{hyperref}
\usepackage{acronym, cite}
\usepackage{colortbl} 
\usepackage{relsize}
\usepackage{siunitx}

\usepackage[ruled,linesnumbered,vlined]{algorithm2e}
\let\oldnl\nl
\newcommand{\nonl}{\renewcommand{\nl}{\let\nl\oldnl}}
 
\usepackage{enumitem}

\newcommand{\myVec}[1]{{\boldsymbol{#1}}}
\newcommand{\myMat}[1]{{\boldsymbol{#1}}}

\acrodef{ai}[AI]{artificial intelligence}
\acrodef{dnn}[DNN]{deep neural network}
\acrodef{sgd}[SGD]{stochastic gradient descent}
\acrodef{mimo}[MIMO]{multiple-input multiple-output}
\acrodef{sic}[SIC]{soft interference cancellation}
\acrodef{mlp}[MLP]{multi-layer perceptron}
\acrodef{ekf}[EKF]{extended Kalman filter}
\acrodef{vi}[VI]{variational inference}
\acrodef{llr}[LLR]{log-likelihood ratio}
\acrodef{ofdm}[OFDM]{orthogonal frequency division multiplexing}
\acrodef{lmmse}[LMMSE]{linear minimum mean-squared error}
\acrodef{zf}[ZF]{zero-forcing}
\acrodef{cfo}[CFO]{carrier frequency offset}
\acrodef{iqmm}[IQMM]{IQ mismatch}
\acrodef{ici}[ICI]{inter-carrier interference}
\acrodef{cnn}[CNN]{convolutional neural network}
\acrodef{ssm}[SSM]{state space model}
\acrodef{snr}[SNR]{signal-to-noise ratio}
\acrodef{map}[MAP]{maximum {\em{a-posteriori}}}
\acrodef{ourdnn}[ESCNN]{element-wise scaled \ac{cnn}}
\acrodef{ltf}[LTF]{long training field}
\acrodef{stf}[STF]{short training field}
\acrodef{awgn}[AWGN]{additive white Gaussian noise}
\acrodef{ber}[BER]{bit error rate}
\acrodef{bler}[BLER]{block error rate}
\acrodef{phy}[PHY]{physical layer}
\acrodef{ls}[LS]{least squares}
\acrodef{ss}[SS]{state-space}
\acrodef{bong}[BONG]{Bayesian online natural gradient}
\acrodef{dlr}[DLR]{diagonal-plus-low-rank}
\acrodef{sdr}[SDR]{software-defined radio}
\acrodef{evd}[EVD]{eigenvalue decomposition}

\acrodef{ou}[OU]{Ornstein--Uhlenbeck}

 \usepackage[all=normal,paragraphs=tight,floats=normal,mathspacing=normal,wordspacing=tight,charwidths=tight,mathdisplays=normal,leading=normal]{savetrees}

\usepackage{xcolor}
\usepackage[normalem]{ulem}
\usepackage{tikz}
\usepackage{booktabs} \DeclareRobustCommand{\NGtag}{\textsuperscript{\textless NG\textgreater}}  \DeclareRobustCommand{\NimrodDel}[1]{{\leavevmode\color{blue}\hypersetup{linkcolor=blue,citecolor=blue,urlcolor=blue}\NGtag\sout{#1}}}  \newsavebox{\NimrodBox}    
\acrodef{elbo}[ELBO]{evidence lower bound}

\newsavebox{\NGmathbox}

\begin{document}

\title{Real-Time Adaptive Deep WiFi Receiver:\\ Rapid Online Learning on SDRs
}

\author{Nimrod Glazer, Gal Francis, Gur Masury, and Nir Shlezinger
\thanks{
 The authors are with the School of ECE, Ben-Gurion University of the Negev, Beer-Sheva, Israel (e-mail: \{glazerni; galfran; masuryg\}@post.bgu.ac.il; nirshl@bgu.ac.il). The work was supported by the European Research Council (ERC) under the ERC starting grant nr. 101163973 (FLAIR) and under the ERC proof-of-concept grant nr. 101292117 (REALCOM).}
 \vspace{-0.2cm}
 }

\maketitle


\begin{abstract}
Deep-learning-based receivers have emerged as a promising approach for coping with the increasing complexity of wireless communication systems. However, their practical deployment remains challenging due to the dynamic nature of wireless channels and the tight latency, computational, and energy constraints of communication hardware. While recent studies have proposed online learning mechanisms for adapting neural receivers to changing channel conditions, most approaches rely on iterative gradient-based optimization  that are unrealistic for deployment and  real-time operation. In this work, we present an embedded demonstration of a real-time continuously adaptive deep-learning-based wireless receiver. Building on recent advances in Bayesian online learning, we cast receiver adaptation as a tracking problem in parameter space and design lightweight online learning via single-step streaming updates. We implement the resulting methodology on an IEEE 802.11g WiFi receiver deployed over a low-cost \ac{sdr} platform, where a compact convolutional neural network augments an analytical channel equalizer and is continuously adapted using information extracted from standard WiFi packets. To enable practical deployment, we develop protocol-aware self-supervised learning mechanisms tailored to WiFi transmissions and introduce a compact  Bayesian adaptation rule suitable for embedded operation. Experimental results show rapid online adaptation latencies  while maintaining reliable communication performance under varying channel conditions. Specifically,  
at $10\%$ \acl{bler}, our \ac{sdr} receiver achieves \acl{snr} improvement of $1.5$ dB compared to gradient-based adaptation and $6.33$ dB relative to conventional equalization in 64-QAM, while continuously training with load of 20 packets per second. 
\end{abstract}

\acresetall

\section{Introduction}
\label{sec:intro}

The increasing complexity of wireless communication systems is driving growing interest in the use of \acf{ai} for physical-layer signal processing~\cite{dai2020deepFull}. Receivers based on \acp{dnn} have emerged as a promising alternative to classical receiver pipelines, capable of learning highly expressive input-output mappings directly from data~\cite{oshea2017introduction}. Recent studies have demonstrated that deep receivers can outperform classical approaches in a variety of challenging scenarios, including  hardware impairments, model mismatches, and complex propagation environments~\cite{doha2025deep}. 
These observations lead to the proposal of numerous different \acs{dnn} architectures  for receiver processing, including recurrent neural networks~\cite{farsad2018neural,shlezinger2019viterbinet}, \acfp{cnn}~\cite{goutay2021machine,farhadi2023deep,eger2026learning}, residual networks~\cite{DeepRx2021,pihlajasalo2023deep}, graph neural networks~\cite{clausius2025joint,liu2025gnn}, variational autoencoders~\cite{caciularu2020unsupervised}, and attention mechanisms~\cite{xie2023comm}.

Despite their potential, the practical deployment of \acs{ai} at the physical layer faces two fundamental challenges~\cite{tong2022nine}. First, wireless channels are inherently dynamic, evolving due to user mobility and environmental changes. Consequently, a neural receiver trained for a specific channel may become suboptimal within milliseconds, necessitating continuous adaptation throughout operation. Second, physical-layer processing is typically executed on embedded  devices that are constrained in latency, computational complexity, memory, and energy consumption. While deep learning methods often rely on large models trained using extensive datasets and numerous learning steps, such procedures are incompatible with  real-time requirements and limited resources. As a result, achieving the potential benefits of \acs{ai} in physical layer communications requires learning mechanisms that are not only accurate, but also rapidly adaptive and sufficiently lightweight to operate  on resource-constrained wireless platforms~\cite{raviv2024adaptive}.

\vspace{-0.2cm}
\subsection*{Related Literature}
Existing approaches for coping with channel variations in \acs{ai}-aided receivers can be broadly categorized into {\em offline} and {\em online} adaptation strategies. The former follows the dominant paradigm in deep learning, whereby a receiver is pre-trained over a large dataset encompassing diverse conditions~\cite{oshea2017introduction,xia2020note}. Several techniques have been proposed to enhance robustness to variations, including ensemble-based architectures that maintain multiple specialized receivers~\cite{raviv2024crc}; incorporating conventional channel estimates as auxiliary inputs~\cite{honkala2021deeprx,goutay2021machine}; hypernetworks that dynamically generate receiver parameters based on side information~\cite{liu2024hypernetwork,raviv2024modular}; and in-context learning mechanisms that utilize channel-related prompts to adapt the receiver behavior during inference~\cite{zecchin2026context}. While these approaches provide a degree of flexibility, they typically rely on highly parameterized architectures with substantial memory and computational requirements, and their performance  depends on the ability of the offline training process to capture future operating conditions, making them susceptible to degradation  in unseen environments.

An alternative paradigm seeks to continuously adapt the receiver using observations collected during operation. To facilitate such online learning, a variety of complementary techniques have been proposed. These include model-based and modular architectures that integrate communication-domain knowledge to reduce the dimensionality and complexity of the learning task~\cite{shlezinger2019deepsic,shlezinger2023model}; meta-learning approaches that optimize the adaptation procedure itself~\cite{park2020learning,raviv2022online}; and change-detection mechanisms that identify when retraining should be triggered~\cite{uzlaner2024concept}. To provide data for online learning, self-supervised adaptation methods have exploited known protocol structures and pilot signals~\cite{aoudia2021end,fischer2022adaptive}, as well as modulation-specific properties~\cite{cohen2022symbol}, to generate training targets online. Additional techniques such as data augmentation~\cite{huang2019data,raviv2022data}, Bayesian learning~\cite{simeone2022,cohen2022bayesian,zecchin2023robust,RavivBayesian2024}, and forward-forward updates~\cite{ali2026lighttune} have been employed to improve data efficiency, robustness, and alleviate dependence on gradient computation. Still,  existing approaches  consider conventional learning  based on empirical risk minimization via numerous optimization iterations, and thus their latency and computational burden  remains a major obstacle to real-time deployment.

Recent advances in Bayesian online learning have introduced a fundamentally different perspective on adaptation, viewing learning as the tracking of a dynamic process in parameter space rather than as repeated optimization over aggregated datasets~\cite{Chang2022on,Chang2023low,titsias2024kalman,gerson2026online}. In particular, recursive Bayesian filtering methods such as \ac{bong} learning~\cite{Jones2024bayesian} adapt model parameters  directly from incoming observations using a single update step as a form of streaming machine learning~\cite{cossu2026practical}. Building on these developments, we recently proposed in \cite{gusakov2025rapid} to cast online adaptation of deep  receivers as a Bayesian tracking problem, enabling rapid single-step learning through variants of \acs{bong} that coincide with Kalman-type filtering. Despite the growing theoretical and algorithmic maturity of this paradigm, its practical viability for continuously adapting wireless receivers {with} reduced latency and computational complexity requires evaluation on working communication systems.

\vspace{-0.2cm}
\subsection*{Contributions}
In this work, we address this gap through a host-assisted \ac{sdr} demonstration of a continuously adaptive \ac{dnn}-aided receiver. Building upon the \acs{bong} framework~\cite{Jones2024bayesian, gusakov2025rapid}, we develop an \acs{ai}-aided WiFi receiver operating over an IEEE 802.11g link and deploy it on a low-cost \acs{sdr} platform. The proposed receiver augments a packet-level analytical equalizer with  a relatively lightweight \mbox{\ac{cnn}} that is continuously trained on each incoming pilot. Our work demonstrates that streaming Bayesian learning can be executed within tight timing constraints in a working SDR link. 

\begin{figure} 
    \centering
    \includegraphics[width=0.9\linewidth]{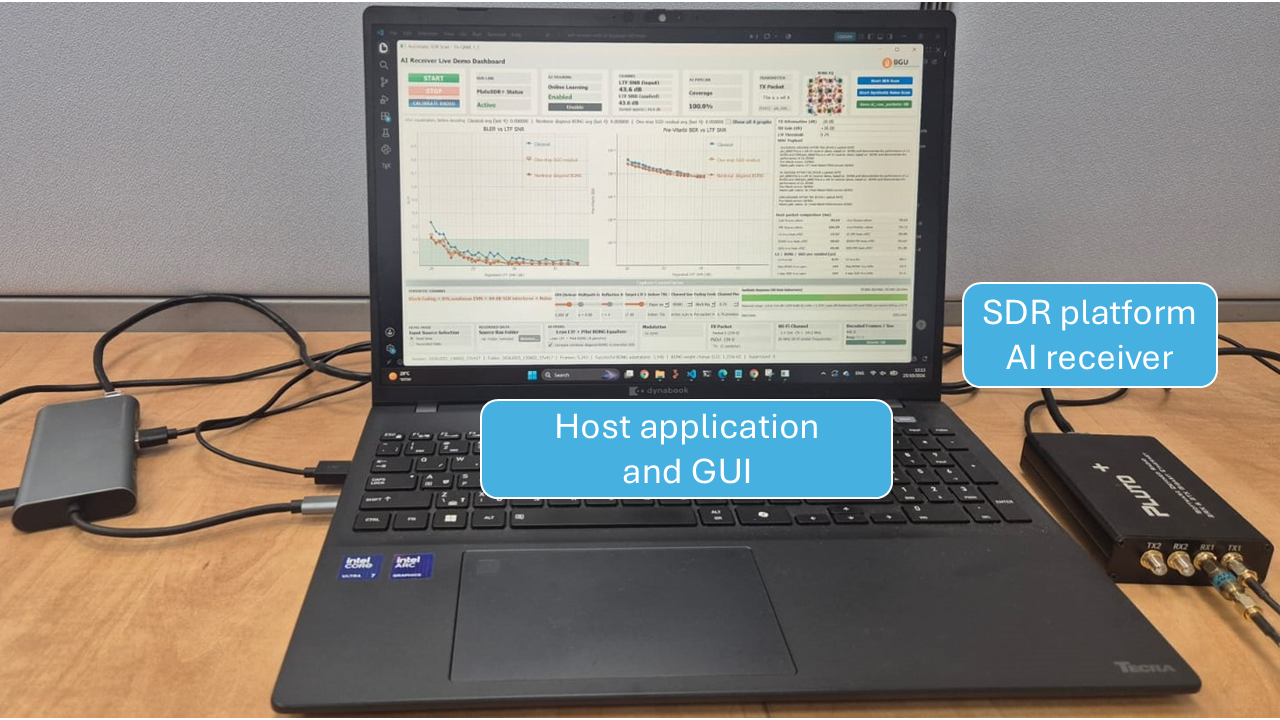}
    \caption{WiFi receiver demonstration platform and dashboard.}
    \label{fig:receiver Demo}
    \vspace{-0.2cm}
\end{figure}

Translating the Bayesian online learning framework of~\cite{gusakov2025rapid} into a practical WiFi receiver requires several non-trivial algorithmic developments. The original framework was formulated for generic multi-user   communications and does not directly account for the specific structure of WiFi transmissions. To enable real-time operation, we develop protocol-aware learning mechanisms that exploit the synchronization preamble  and the four known pilots in each L-SIG DATA symbol for self-supervised adaptation. Furthermore, we introduce a reduced-complexity Bayesian adaptation rule based on tracking a subset of the adaptive receiver parameters,  reducing the computational burden associated with online learning while preserving the ability to perform rapid streaming adaptation, and develop a holistic system demonstrator with dedicated user interface and embedded software. 

Our main contributions are summarized as follows:
\begin{itemize}
\item \textbf{Host-assisted demonstration of adaptive deep receivers:}
We present an \ac{sdr} implementation of a continuously adaptive deep-learning-based wireless receiver. The system,  depicted in Fig.~\mbox{\ref{fig:receiver Demo}}, is comprised of embedded software and dedicated host interface realizing a practical IEEE 802.11g link using low-cost \mbox{\ac{sdr}} hardware. In doing so, we demonstrate the feasibility of online adaptation under realistic communication constraints, and its ability to outperform conventional WiFi receiver processing.
\item \textbf{Deployed online Bayesian learning:}
We demonstrate that Bayesian streaming adaptation can be executed within the timing constraints of practical wireless systems, enabling continuous receiver adaptation using single-step updates within each packet. Experimental results show processing time for both training and equalization of a similar order as conventional LS-MMSE in the same implementation. 
\item \textbf{Protocol-aware online learning for WiFi receivers:}
We develop a set of WiFi-specific adaptations that enable self-supervised online learning directly from standard protocol signaling. These include packet-level adaptation from synchronization preambles (spanning all subcarriers) and frame-level training from pilots (that use fixed four subcarriers), as well as mechanisms for handling the mismatch between the modulations available during adaptation and those encountered in data detection. 
\item \textbf{Reduced-complexity adaptation:}
We specialize a low-complexity variant of the \ac{bong} framework that bounds the computational complexity of online adaptation, facilitating deployment on embedded communication hardware.
\end{itemize}

\vspace{-0.2cm}
\subsection*{Organization and Notations}
The rest of this paper is structured as follows. Section~\ref{sec:System Model and Preliminaries} presents the WiFi system model and the objective of the proof-of-concept. Section~\ref{sec:Method} describes the online learning algorithm and its specialization to WiFi data structure.  Section~\ref{sec:demo} reviews the overall \acs{sdr} proof-of-concept along with representative experimental results, while Section~\ref{sec:conclusion} provides concluding remarks.

Throughout this paper, we use boldface lowercase and uppercase letters for vectors (e.g. $\myVec{x}$) and matrices (e.g. $\myMat{M}$), respectively. 
We use $\myMat{I}$ for the identity matrix, $\mathbb{R}$ for the set of real numbers, and $\mathbb{C}$ for the set of complex numbers.



\section{System Model and Preliminaries}
\label{sec:System Model and Preliminaries}   
In this section we introduce the system model for which we design our adaptive deep WiFi receiver. We start by reviewing the WiFi communication model in Subsection~\ref{subsec:TxModel}. Then, we provide a generic formulation of an \acs{ai}-aided receiver in Subsection~\ref{subsec:NNRx}, and formulate our design objective in Subsection~\ref{ssec:Objective}.

\subsection{IEEE 802.11g Communication Model}
\label{subsec:TxModel}

\subsubsection{Transmission Scheme}
We consider an IEEE 802.11g WiFi link operating over a $20$ MHz bandwidth. Transmission is carried out using \acf{ofdm} with an $N=64$-point transform, of which $N_{\rm act}=52$ subcarriers are active. 
The active subcarriers consist of $N_{\rm data}=48$ data subcarriers and $N_{\rm pilot}=4$ pilot subcarriers. We denote their corresponding index sets by $\mathcal{D}$ and $\mathcal{P}$, respectively, such that 
$|\mathcal{D}|=N_{\rm data}$ and $|\mathcal{P}|=N_{\rm pilot}$.
The transmitted information is organized into packets, each consisting of a preamble followed by a sequence of \acs{ofdm} symbols.

\begin{figure}
    \centering
    \includegraphics[width=\linewidth]{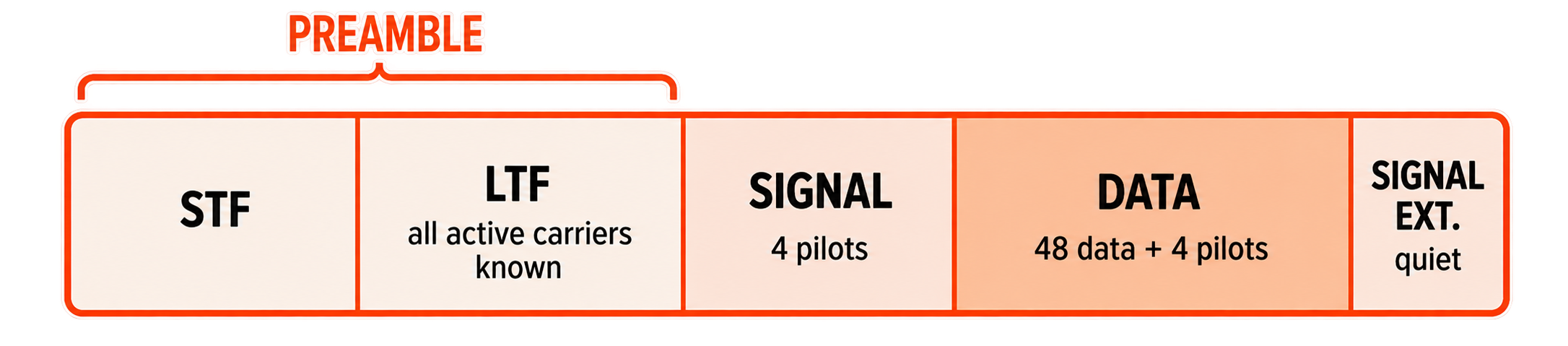}
    \caption{{IEEE 802.11g \acs{ofdm} packet structure.}}
    \label{fig:WiFiFrame1}
\end{figure}

Let $\myVec{b}_{t}^{(l)}\in\{0,1\}^{B_{t}^{(l)}}$ denote the vector of coded bits mapped to the data subcarriers of the $l$th \acs{ofdm} symbol of the $t$th packet, where $B_{t}^{(l)}$ depends on the modulation order. The corresponding vector of transmitted constellation symbols is denoted by
\begin{equation}
\myVec{s}_t^{(l)} \in \left(\mathcal{S}_{t}^{(l)}\right)^{N_{\rm data}},
\label{eqn:TxSymbols}
\end{equation}
where $\mathcal{S}_{t}^{(l)}$ denotes the modulation alphabet used for the data subcarriers. In this work, the data symbols may be modulated using BPSK, QPSK,  16-QAM, or 64-QAM, i.e.,   $|\mathcal{S}_{t}^{(l)}|=2, 4, 16$, and $64$, respectively. 
The mapping between $\myVec{b}_t^{(l)}$ and $\myVec{s}_t^{(l)}$ follows  the standard IEEE 802.11g modulation and coding procedure.

In addition to the data symbols, each \acs{ofdm} symbol contains four pilot symbols, which we collect in $\myVec{p}_t^{(l)}\in\{-1,+1\}^{N_{\rm pilot}}$. 
Unlike the data symbols, these BPSK-modulated pilot values are predetermined and thus known to the receiver. Accordingly, we denote the complete transmitted frequency-domain \acs{ofdm} vector by $\myVec{x}_t^{(l)}\in\mathbb{C}^{N}$, whose entries contain $\myVec{s}_t^{(l)}$ on the data subcarriers $\mathcal{D}$, $\myVec{p}_t^{(l)}$ on the pilot subcarriers $\mathcal{P}$, and zeros on  the remaining inactive subcarriers.

Each packet begins with the standard IEEE 802.11g preamble, comprised of a \acf{stf}, used primarily for frame detection and synchronization, followed by a modulated \ac{ltf}. The latter contains two repeated training symbols, whose transmitted frequency-domain values are predetermined and known to the receiver; we collectively denote them by $\myVec{x}_t^{\rm LTF}$. The active \ac{ltf} subcarriers employ known BPSK-modulated values and are traditionally used for synchronization and channel estimation. 
Following the preamble, the packet contains the legacy signal (L-SIG) field, 
constituting the physical layer (PHY) header and specifying the modulation and coding scheme and payload length, followed by a sequence of data-bearing \acs{ofdm} symbols, indexed by $l\geq1$, as illustrated in Fig.~\ref{fig:WiFiFrame1}. 
Consequently, the IEEE 802.11g waveform naturally provides the receiver with known transmitted symbols both through the packet-level \ac{ltf} and through the pilot subcarriers embedded in the subsequent \acs{ofdm} symbols.

\subsubsection{Channel Modelling}
Following synchronization, cyclic-prefix removal, and \acs{ofdm} demodulation, the received frequency-domain vector corresponding to the $l$th \acs{ofdm} symbol of packet $t$ is denoted by $\myVec{r}_t^{(l)}\in\mathbb{C}^{N}$.
Rather than assuming a specific parametric channel model, we characterize the received signal through the generic conditional probability density
\begin{equation} 
p_{t,l}(\myVec r\mid\myVec x)=p_{\myVec r_t^{(l)}\mid\myVec x_t^{(l)}}(\myVec r\mid\myVec x). 
\label{eqn:ChannelModel}
\end{equation}
which denotes the conditional density of the received frequency-domain observation when $\myVec{x}$ is transmitted. This distribution captures the combined effects of wireless propagation, interference, synchronization imperfections, hardware impairments, and receiver noise, and allows the receiver to operate without relying on an explicit parametric description of these effects.

The propagation conditions are typically approximately stationary over the short duration of a WiFi packet, while potentially varying considerably between consecutive packets due to mobility and environmental changes. At the same time, residual synchronization and hardware effects may induce additional symbol-to-symbol variations within a packet. We therefore allow the conditional distribution in \eqref{eqn:ChannelModel} to depend on both the packet index $t$ and the \acs{ofdm}-symbol index $l$. 

\subsection{Neural Equalization}
\label{subsec:NNRx}

Conventional IEEE 802.11g receivers estimate the channel response from 
known preamble symbols and subsequently apply model-based equalization to compensate for channel distortions prior to symbol demapping and channel decoding. In this work, we consider \mbox{\ac{ai}}-aided receivers in which the equalization operation is carried out by a \mbox{\ac{dnn}}, while the subsequent demapping and decoding stages remain conventional. 

Specifically, let $\tilde{\myVec{\theta}}_{t,l}$ denote the  parameters of the neural equalizer used for the $l$th \acs{ofdm} symbol of packet $t$. We allow the parameters to depend on both $t$ and $l$ to accommodate online  adaptation across packets as well as within a packet. The neural equalizer maps the received frequency-domain vector $\myVec{r}_t^{(l)}\in\mathbb{C}^{N}$ to 
\begin{equation} 
\hat{\myVec{s}}_t^{(l)} = \;g^{\rm D}_{\tilde{\myVec{\theta}}_{t,l}} \left(\myVec{r}_t^{(l)}\right)\in\mathbb{C}^{N_{\rm data}},
\label{eqn:NNRx}
\end{equation}
where $\hat{\myVec{s}}_t^{(l)}$ contains estimates of the transmitted  constellation symbols $\myVec{s}_t^{(l)}$ on the $N_{\rm data}=48$ data  subcarriers.

The equalized symbols are  passed to a conventional modulation-dependent demapper. Denoting this operation for constellation $\mathcal{S}$ by $\mathcal{M}_{\mathcal{S}}(\cdot)$, the resulting coded-bit estimates are
\begin{equation}
\hat{\myVec{b}}_t^{(l)} = \mathcal{M}_{\mathcal{S}_t^{(l)}}\left(\hat{\myVec{s}}_t^{(l)} \right) \in\{0,1\}^{B_t^{(l)}}.
\label{eqn:NNRxBits}
\end{equation}
In the receiver considered in this work, $\mathcal{M}_{\mathcal{S}}(\cdot)$ computes per-bit soft metrics from $\hat{\myVec{s}}_t^{(l)}$, that feed a soft-input Viterbi decoder.

\subsection{Objective}
\label{ssec:Objective}

Our goal is to develop an online learning mechanism that enables the neural equalizer introduced in Subsection~\ref{subsec:NNRx} to continuously adapt to time-varying conditions. The receiver operates causally: when processing the $l$th \acs{ofdm} symbol of packet $t$, its equalizer parameters $\myVec{\theta}_{t,l}$ may depend only on information available up to that point in the received signal. The resulting adaptive receiver should maintain reliable data detection as  the underlying input-output relation in \eqref{eqn:ChannelModel} evolves over time.

Our objective is to maintain reliable decoded payload recovery, evaluated in \ac{bler}, through causal adaptation within the receiver processing budget.  Unlike conventional offline learning, the transmitted payload labels are not available to the receiver during operation. Online adaptation must therefore rely on supervision naturally provided by the communication  protocol. In IEEE 802.11g, such supervision is available at multiple time scales: the \ac{ltf} provides known transmitted symbols across the active bandwidth at the beginning of every packet, while the four pilots embedded  in each subsequent \acs{ofdm} symbol provide additional known transmitted symbols throughout the packet. Thus, adaptation must be performed from a causal stream of sparse protocol-provided observations rather than from an externally labeled training set.
This gives rise to the following challenges:
\begin{enumerate}[label={C\arabic*}]
\item \label{itm:latency}
\textbf{Real-time inference and adaptation:} The neural equalizer must perform inference and update its parameters fast enough to keep pace with the incoming WiFi transmission. Consequently, online learning  must incur sufficiently low computational and memory overhead to enable continuous operation on resource-constrained receiver platforms.

\item \label{itm:fewshot}
\textbf{Limited supervision:} The protocol provides  a small amount of labeled information. The \ac{ltf} supplies known symbols spanning the active subcarriers only at the beginning of each packet, while every subsequent \acs{ofdm} symbol contains merely four known pilot symbols. Effective adaptation must therefore operate from sparse streaming supervision.

\item \label{itm:modulation}
\textbf{Modulation mismatch:} The known \ac{ltf} and pilots are BPSK-modulated, whereas the payload may employ higher-order modulations. 
\end{enumerate}


\section{Online Self-Adaptive WiFi Deep Receiver}
\label{sec:Method}

\begin{figure*}
    \centering
    \includegraphics[width=0.9\linewidth]{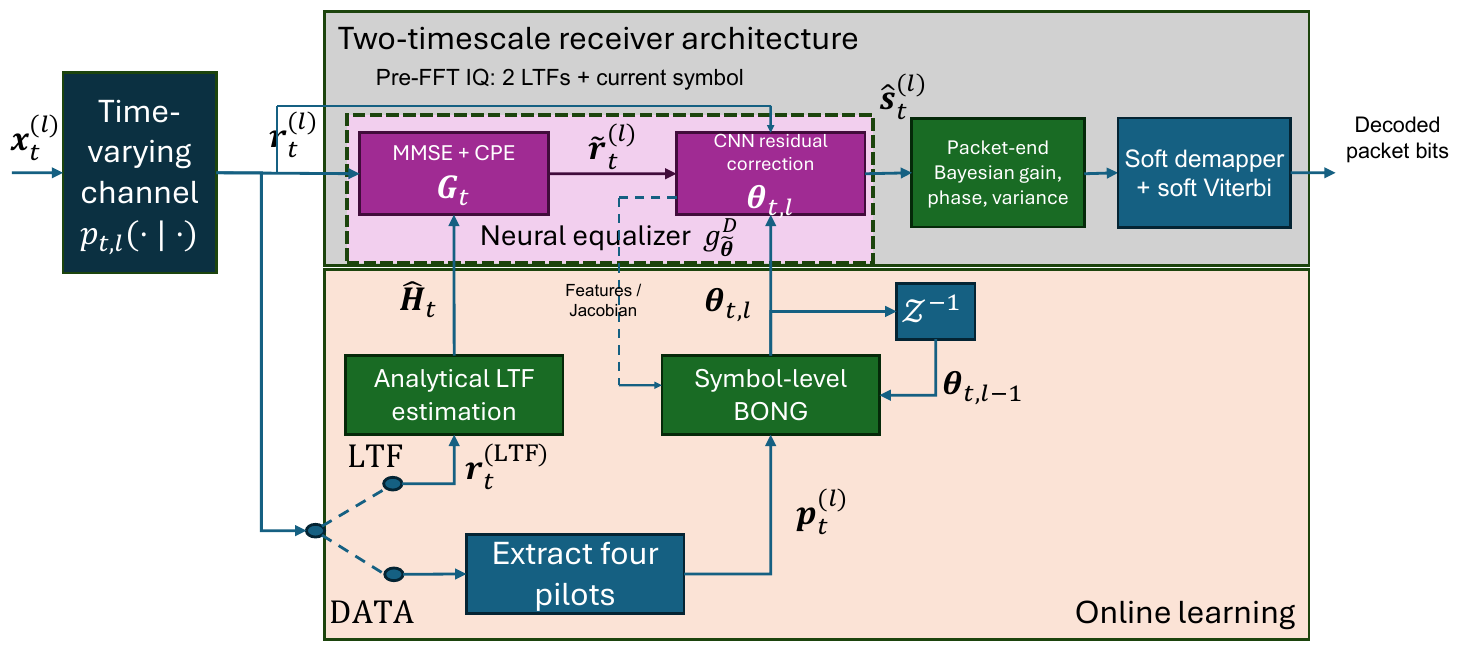}
    \caption{Two-timescale receiver. An analytical  equalizer and CNN, whose parameters are updated by symbol-level BONG from the four pilots.}
    \label{fig:SystemDiagram1}
    \vspace{-0.2cm}
\end{figure*}

In this section, we present the proposed self-adaptive WiFi receiver. The key idea is to exploit the protocol-provided supervision of Section~\ref{sec:System Model and Preliminaries} at two complementary time scales. At the packet level, the known \ac{ltf} symbols are used to  estimate the channel and form a per-subcarrier  equalizer that compensates for the dominant channel response. At the \ac{ofdm}-symbol level, the four known pilots are used to continuously adapt a lightweight \ac{cnn} that refines the equalized signal and tracks faster residual variations. Accordingly, the receiver is parameterized by a packet-level filter state $\myVec{c}_t$ and a symbol-level neural state $\myVec{\theta}_{t,l}$, which are updated causally from the \ac{ltf} and pilot observations, respectively, as illustrated in Fig.~\ref{fig:SystemDiagram1}. Subsection~\ref{ssec:Architecture} describes the resulting two-timescale receiver architecture, while Subsection~\ref{ssec:bong} presents the Bayesian online learning mechanism used to update the neural state, together with the closed-form LTF fit, using single-step streaming observations.

\subsection{Two-Timescale Adaptive Receiver Architecture}
\label{ssec:Architecture}
The receiver architecture instantiates the generic neural equalization mapping introduced in Subsection~\ref{subsec:NNRx} using two cascaded adaptive components, such that the overall parameters $\tilde{\myVec{\theta}}_{t,l}$ of \eqref{eqn:NNRx} are divided into two subsets that are updated at different rates. The first is a low-dimensional linear filter that is updated once per packet from the \ac{ltf}; the second is a neural equalizer that operates on every \ac{ofdm} symbol and is adapted from its known pilots. This decomposition associates the slowly varying frequency-selective channel response with a compact packet-level state, while assigning the residual symbol-dependent distortions to the neural component.

\subsubsection{Packet-Level  Input Filter}

We represent the packet-level channel estimate by a short time-domain filter $\myVec{c}_t \in \mathbb{C}^{L}$, where $L\ll N$ denotes its number of taps. Its corresponding frequency-domain response over the active subcarriers is
\begin{equation}
    {\widehat{\myVec{H}}_t} =   \myMat{F}_{\mathcal A}\myVec{c}_t    \in\mathbb{C}^{N_{\rm act}},
\label{eq:filter-response}
\end{equation}
where $\myMat{F}_{\mathcal A}\in\mathbb{C}^{N_{\rm act}\times L}$ contains the rows of the $N$-point Fourier transform associated with the active-subcarrier set $\mathcal A=\mathcal D\cup\mathcal P$. The equalizer applied to each active subcarrier $k$ is the regularized inverse $[\myVec G_t]_k=[\widehat{\myVec H}_t]_k^{*}/(|[\widehat{\myVec H}_t]_k|^2+\lambda_k)$, 
where $\lambda_k$ is the per-carrier noise estimate obtained from the difference of the two LTF repetitions. 
For the $l$th \ac{ofdm} symbol of packet $t$, let $\myVec{r}_{t,\mathcal A}^{(l)}\in\mathbb{C}^{N_{\rm act}}$ denote the received vector restricted to the active subcarriers. The output of the packet-level filter is
\begin{equation}
    \widetilde{\myVec{r}}_t^{(l)}  = \myVec{G}_t \odot \myVec{r}_{t,\mathcal A}^{(l)},
\label{eq:packet-filter-output}
\end{equation}
where $\odot$ denotes element-wise multiplication.

The filter coefficients $\myVec{c}_t$ are estimated from the \ac{ltf} symbols at the beginning of packet $t$ (see Subsection~\ref{ssec:ChEst}). Consequently, the same  $\myVec{G}_t$ is applied to the subsequent \ac{ofdm} symbols of that packet. This construction provides a low-dimensional representation of the packet-dependent channel correction while avoiding the need to independently adapt one coefficient per subcarrier. The specific number of filter taps used in the proof-of-concept implementation is detailed in Section~\ref{sec:demo}.

\subsubsection{OFDM-Symbol-Level Neural Equalizer}

The packet-level filter compensates for the initial channel response, but the effective input-output relation may also vary between \ac{ofdm} symbols. We therefore process $\widetilde{\myVec{r}}_t^{(l)}$ using a lightweight \ac{cnn}, whose parameters are denoted by $\myVec{\theta}_{t,l}\in\mathbb{R}^{P}$.
We write its input-output mapping as
\begin{equation}
    \myVec{z}_t^{(l)}  = f_{\rm N} \left( \widetilde{\myVec{r}}_t^{(l)}; \myVec{\theta}_{t,l} \right) \in\mathbb{C}^{N_{\rm act}},
\label{eq:cnn-mapping}
\end{equation}
where $\myVec{z}_t^{(l)}$ contains equalized  estimates on all active subcarriers.

Let $\mathcal{P}_{\mathcal D}(\cdot)$ and $\mathcal{P}_{\mathcal P}(\cdot)$ denote restriction to the DATA and pilot subcarriers, respectively. The DATA output of the receiver is then
\begin{equation}
    \hat{\myVec{s}}_t^{(l)}  = \mathcal{P}_{\mathcal D} \left( \myVec{z}_t^{(l)} \right) \in\mathbb{C}^{N_{\rm data}},
\label{eq:data-output}
\end{equation}
which is subsequently passed to the conventional modulation-dependent soft demapper $ \mathcal{M}_{\mathcal S_t^{(l)}}(\cdot)$ defined in Subsection~\ref{subsec:NNRx}. Accordingly, the generic receiver mapping of~\eqref{eqn:NNRx} is instantiated as
\begin{equation}
g_{\tilde{\myVec{\theta}}_{t,l} =[ \myMat{G}_t, \myVec{\theta}_{t,l}]}^{\rm D} \left(\myVec r_t^{(l)}\right) 
=\mathcal P_{\mathcal D} \left[ f_{\rm N}\left( \myVec G_t\odot\myVec r_{t,\mathcal A}^{(l)}; \myVec{\theta}_{t,l} \right) \right].
\label{eq:instantiated-receiver}
\end{equation}

The remaining outputs of the same neural mapping correspond to the four known pilot locations,
\begin{equation}
    \hat{\myVec{p}}_t^{(l)} = \mathcal{P}_{\mathcal P} \left( \myVec{z}_t^{(l)} \right) \in\mathbb{C}^{N_{\rm pilot}}.
\label{eq:pilot-output}
\end{equation}
Since the transmitted pilot vector $\myVec p_t^{(l)}$ is known, the discrepancy between $\hat{\myVec p}_t^{(l)}$ and $\myVec p_t^{(l)}$ provides a self-supervised observation for adapting $\myVec{\theta}_{t,l}$. This adaptation is performed before processing the next \ac{ofdm} symbol, allowing the neural state to evolve within the packet without requiring the transmitted DATA symbols.

The resulting receiver therefore contains two coupled adaptive processes operating at distinct rates. 
The first tracks packet-to-packet variations through the frequency-dense \ac{ltf}, while the second tracks intra-packet variations through the sparse pilots embedded in every \ac{ofdm} symbol. Subsection~\ref{ssec:bong} next formulates the pilots-based updates as Bayesian online tracking problems, while the packet-to-packet variations are based on the fitting procedure detailed in Subsection~\ref{ssec:ChEst}.

\subsection{Online Bayesian Learning}
\label{ssec:bong}
To rapidly adapt the \ac{cnn} from pilots, we deviate from standard \ac{dnn} training conventions, which optimize a loss over accumulated observations, and cast adaptation as Bayesian tracking of time-varying receiver parameters. Following the \ac{bong} framework~\cite{Jones2024bayesian}, each newly available pilots induce a single predict-update step on a Gaussian belief over the corresponding parameters. We first formulate this update generically and then specialize it to  the \ac{ofdm}-symbol-level neural equalizer.

\subsubsection{Bayesian Parameter Tracking}

Consider an adaptive neural module with real-valued parameter state $\myVec{\xi}_n\in\mathbb{R}^{P}$ at its $n$th update. We model the {\em desired parameters} denoted $\myVec{\xi}_n^{\star}$ as a slowly varying latent process,
\begin{equation}
    \myVec{\xi}_n^{\star} = \gamma\cdot \myVec{\xi}_{n-1}^{\star} + \myVec{w}_n,
    \qquad
    \myVec{w}_n \sim \mathcal{N} \left( \myVec{0}, \myMat{Q} \right),
\label{eq:bong-state}
\end{equation}
where $\myMat{Q}$ controls the rate at which the module is allowed
to adapt, and $\gamma>0$ is a hyperparameters. Consequently, given a posterior belief $q_{n-1}(\myVec{\xi}) = \mathcal{N} \left( \myVec{\mu}_{n-1}, \myMat{\Sigma}_{n-1} \right)$, the predictive belief before observing the next symbol is
\begin{equation}
\myVec{\mu}_{n|n-1} = \gamma \cdot \myVec{\mu}_{n-1},\quad 
\myMat{\Sigma}_{n|n-1} =
   \gamma^2 \myMat{\Sigma}_{n-1} + \myMat{Q} .
\label{eq:bong-predict}
\end{equation}

At update $n$, the module receives a known target $\myVec{y}_n$ (e.g., pilots) together with an input $\myVec{x}_n$ (e.g., channel output), and we assume that the optimal model $\myVec{\xi}_n^{\star}$ induces a relationship  
\begin{equation}
\!\myVec{y}_n\!=\! h \!\left( \myVec{x}_n; \myVec{\xi}_n^{\star} \right)\! +\! \myVec{v}_n^,
\quad
\myVec{v}_n \!\sim\! \mathcal{N} \left( \myVec{0}, \myMat{R} \right),
\label{eq:bong-observation}
\end{equation}
where $\myMat{R}$ is the obserbation noise covariance. For instance, \eqref{eq:bong-observation} implies that applying the desired receiver to the channel output yields an estimate of the pilots with noise $\myVec{v}_n$. 

Equations \eqref{eq:bong-state} and \eqref{eq:bong-observation} cast online learning dynamics as a state-space model~\cite{gusakov2025rapid}, in which adaptation can be done via extended Kalman filtering.  
Linearizing the observation mapping around the predictive mean gives
$\myMat{J}_n = \left. \frac{\partial h(\myVec{x}_n;\myVec{\xi})} {\partial \myVec{\xi}} \right|_{ \myVec{\xi}=\myVec{\mu}_{n|n-1} }$. 
Under the Gaussian approximation, the corresponding single-step \ac{bong} update can be written in information form as
\begin{subequations}
\label{eq:bong-update}
\begin{align}
\myMat{\Pi}_n &= \myMat{\Pi}_{n|n-1} + \myMat{J}_n^{\mathsf T} \myMat{R}^{-1} \myMat{J}_n,
\label{eq:bong-update-precision}\\
\myVec{\mu}_n &= \myVec{\mu}_{n|n-1} + \myMat{\Pi}_n^{-1} \myMat{J}_n^{\mathsf T} \myMat{R}^{-1} \myVec{e}_n,
\label{eq:bong-update-mean}
\end{align}
\end{subequations}
where  $\myVec{e}_n = \myVec{y}_n - h \big( \myVec{x}_n; \myVec{\mu}_{n|n-1} \big)$,
and $\myMat{\Pi}_{n|n-1} = \myMat{\Sigma}_{n|n-1}^{-1}$.
Thus, every available observation results in only one local uncertainty-aware parameter update. 
The particular covariance structure used to realize \eqref{eq:bong-update} determines the computational and memory cost. The concrete reduced-complexity representations employed in our proof-of-concept are specified in Section~\ref{sec:demo}.

\subsubsection{Symbol-Level BONG from the Pilots}

The \ac{cnn} is adapted at the faster \ac{ofdm}-symbol time scale. For symbol $l$ of packet $t$, the packet-level filter first produces 
$\widetilde{\myVec r}_t^{(l)}$ as in \eqref{eq:packet-filter-output}. The CNN prediction over the active subcarriers is $\myVec z_t^{(l)}$ obtained via \eqref{eq:cnn-mapping}.  
Because the pilots on $\mathcal P$ are known, we define the real embedding $\mathcal{R}(\myVec a) \triangleq \big[  \Re\{\myVec a\};  \Im\{\myVec a\} \big]$, and the  observation model \eqref{eq:bong-observation} as
\begin{equation*}
\myVec y_{t,l}^{\rm N} = \mathcal R \left( \myVec p_t^{(l)} \right),
 \quad 
h_{\rm N} \left( \widetilde{\myVec r}_t^{(l)}; \myVec\theta \right)
= \mathcal R \left[ \mathcal P_{\mathcal P} \left( f_{\rm N} \left( \widetilde{\myVec r}_t^{(l)}; \myVec\theta \right) \right) \right].
\end{equation*}
Thus, although the CNN processes all active subcarriers, its online supervision is obtained solely from its four pilot outputs.

Let $\myVec{\mu}_{t,l|l-1}^{\rm N}$ and $\myMat{\Sigma}_{t,l|l-1}^{\rm N}$ denote the predicted neural-parameter belief prior to observing the pilots of symbol $l$. 
Applying the single-step update in \eqref{eq:bong-update} using the known pilots yields the posterior $(\myVec{\mu}_{t,l}^{\rm N}, \myMat{\Sigma}_{t,l}^{\rm N})$. The neural equalizer parameters are then set to $\myVec{\theta}_{t,l} = \myVec{\mu}_{t,l}^{\rm N}$. 
Since the pilots and DATA carriers belong to the same  \ac{ofdm} symbol, the pilots are in time for DATA demapping. The updated parameters can therefore be used to equalize the DATA subcarriers of that same symbol. 

\subsection{Packet-Level Filter Fitting}
\label{ssec:ChEst}
The initial filtering stage is designed to cope with packet-to-packet variations via the channel estimates in \eqref{eq:filter-response}, which are obtained using  a simple channel estimate procedure based on LTF fitting. 
Let $\myVec{r}_{t,q,\mathcal A}^{\rm LTF}$ denote the received active subcarriers of the $q$th known \ac{ltf} repetition in packet $t$ (i.e., $q\in\{1,2\}$), and let $\myVec{s}_{\mathcal A}^{\rm LTF}$ denote its known transmitted frequency-domain vector. Since the known LTF values are $\pm1$, the LTF channel estimates are 
\begin{equation}
 \bar{\myVec{h}}_{t}^{\rm LTF} =\frac{1}{2}\sum_{q=1}^{2}\myVec{r}_{t,q,\mathcal A}^{\rm LTF} \odot \myVec{s}_{\mathcal A}^{\rm LTF} ,  
\end{equation}
where $ \odot $ denotes element-wise multiplication. 
To support the compact representation model in  \eqref{eq:filter-response}, we set its compact representation vector to be ${\myVec c}_t=\myMat F_{\mathcal A}^{\dagger}\bar{\myVec h}_t^{\rm LTF}$, where $\dagger$ denotes the Moore--Penrose pseudoinverse. Note that when setting the number of taps to be $L=N_{\rm act}$, we obtain that $\hat{\myMat{H}}_t =  \bar{\myVec{h}}_{t}^{\rm LTF}$, i.e., the complete channel estimate is utilized.  

\subsection{Discussion}
\label{subsec:discussion}

The proposed architecture addresses the challenges formulated in Subsection~\ref{ssec:Objective} by matching the receiver adaptation timescale to the structure of the supervision available in the WiFi waveform. At the packet level, the frequency-dense \ac{ltf}  observations are used to obtain the low-dimensional filter $\myVec c_t$, thereby capturing the dominant packet-to-packet channel variation from a small number of adaptive parameters. At the faster \ac{ofdm}-symbol level, the four known pilots provide a causal stream of observations for updating the neural equalizer parameters $\myVec\theta_{t,l}$. The neural parameters are updated through a single Bayesian predict-update step for each newly available pilot observation,  while the LTF fit is a single closed-form update, directly addressing~\ref{itm:latency}. Moreover, all online supervision is obtained from protocol-defined symbols, with no access to transmitted DATA labels, addressing~\ref{itm:fewshot}. Finally, because the learned receiver performs equalization prior to the conventional modulation-dependent demapper, the BPSK-modulated \ac{ltf} and pilots can be used to adapt a receiver that is subsequently applied to higher-order DATA constellations, addressing~\ref{itm:modulation}.

The two-timescale decomposition also limits the state that must be adapted at each update. The packet-level fit estimates only $2L$ real parameters, rather than an independent complex coefficient for every subcarrier, while the symbol-level recursion updates only the parameters of the lightweight neural equalizer from four pilot observations. The uncertainty maintained by BONG affects only the adaptation rule; inference itself uses the posterior means  $\hat{\myVec c}_t$ and $\myVec\theta_{t,l}$ and therefore requires a single deterministic receiver evaluation. The exact memory and  computational costs depend on the covariance representation and neural architecture used to realize these updates, and are specified together with  the concrete SDR implementation in Section~\ref{sec:demo}. 

\section{SDR Proof-of-Concept}
\label{sec:demo}
The previous section presented the algorithmic foundations of the proposed self-adaptive deep WiFi receiver. While our formulations were motivated by the practical constraints of embedded wireless systems, it remains to be shown that they can  be realized on actual communication hardware and support real-time operation. In this section, we bridge this gap by describing a complete proof-of-concept implementation of the proposed receiver on a low-cost \ac{sdr} platform\footnote{The  code and  hyperparameters can be found at {\url{https://github.com/nimrodgl/Real-Time-Adaptive-Deep-WiFi-Receiver}}}. To that aim, we first detail how the proposed \ac{ai} module is integrated into the overall receiver processing chain in Subsection~\mbox{\ref{ssec:implementation}}. Then, we explain the experimental platform and the host application developed for monitoring and controlling the adaptive receiver in Subsection~\mbox{\ref{ssec:platform}}. We conclude with a series of experimental results in Subsection~\mbox{\ref{ssec:results}}, where we demonstrate that continuously adaptive deep receivers are not merely a simulation concept, but can be deployed and executed on constrained hardware while maintaining compatibility with standard WiFi transmissions.

\subsection{Adaptive Receiver Implementation}
\label{ssec:implementation}
\subsubsection{Architecture} 
The proof-of-concept is implemented via the two-timescale receiver of Section~\ref{sec:Method} using a short packet-level filter followed by a lightweight residual \ac{cnn}. For the packet-level component, we set the filter length in~\eqref{eq:filter-response} to $L=6$ for BPSK/ QPSK packet and to  $L=N_{\rm act}=52$ for 16/64-QAM packets.  
The neural equalizer uses two Conv1D layer with intermediate  modReLU activation.  The corrected active-subcarrier vector is  $\myVec z_t^{(l)}$ defined in~\eqref{eq:cnn-mapping}, from which the DATA and pilot entries are selected as in~\eqref{eq:data-output} and \eqref{eq:pilot-output}, respectively. 



\subsubsection{Compared Algorithms} 
We compare our online self-adaptive deep receiver, termed {\em CNN-BONG}, with two benchmark algorithms: 
$(i)$ an analytical equalizer based on \ac{ls}-MMSE; and $(ii)$ a neural equalizer with the same CNN architecture that is trained using standard streaming gradient descent (termed {\em CNN-SGD}).  
All three compared receivers apply the same causal two-state pilot phase/frequency tracker, reset at each packet, and the same soft demapper and soft Viterbi decoder. Each receiver supplies, per DATA symbol and carrier, its equalized value, a complex gain and a noise variance: LS-MMSE uses its MMSE gain and noise estimate, whereas the CNN receivers scale the LTF gain by the linearized response gain of the CNN and use a pilot-floored noise variance. 

\begin{figure*}
    \centering
    \includegraphics[width=0.7\linewidth, trim=0 0 0 1cm, clip]{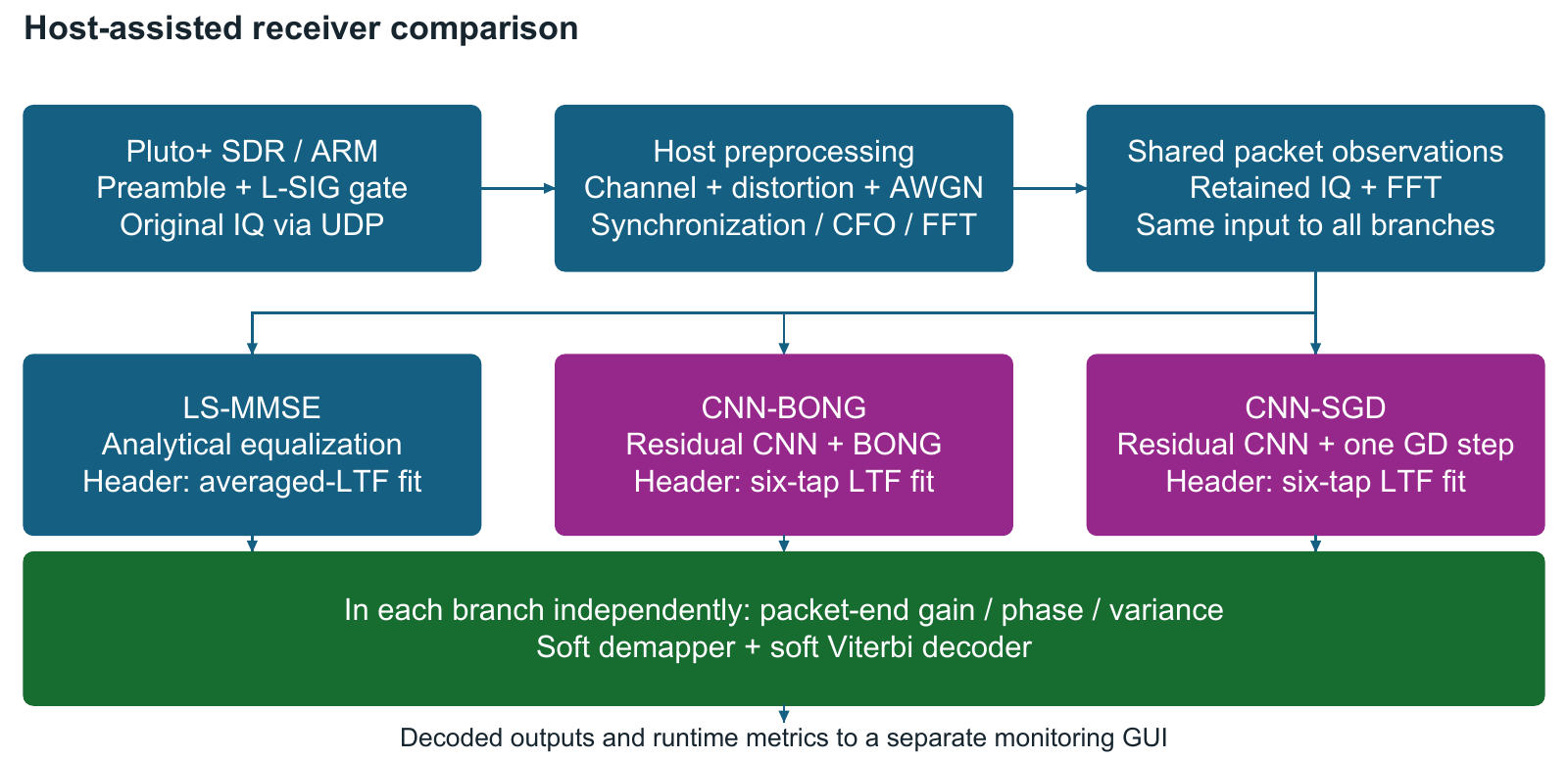}
    \caption{Host-assisted test platform. The same synchronized
    frequency-domain packet observations are processed by independent
    conventional {LS-MMSE}, proposed {CNN-}BONG, and one-step {CNN-}SGD receiver branches{, each followed by the same packet-end stage, soft demapper and soft Viterbi decoder}.
    Their decoded outputs and runtimes are reported to a
     monitoring application.}
    \label{fig:system_architecture}
\end{figure*}

\subsubsection{Online Learning}
We  specialize the \ac{bong} recursion of Subsection~\ref{ssec:bong} to bound the memory and computational cost of online uncertainty tracking.  The update is evaluated in observation space, which is equivalent to \eqref{eq:bong-update}, using Cholesky solves and a Joseph-form covariance update. Within a packet, prediction uses $\gamma=1$. As in Section~\ref{sec:Method}, the uncertainty representation affects only the adaptation step, while receiver inference uses the posterior means.

\subsection{Test Platform and Host Application}
\label{ssec:platform}
\subsubsection{Test Platform}
The proof-of-concept is implemented as a host-assisted IEEE~802.11g receiver built around a Pluto+ \ac{sdr} connected to a commodity host computer. The \ac{sdr} provides the RF transmit and receive interface, while the host application manages receiver processing,  adaptation, and benchmarking via a graphical user interface.  On the receive side, the SDR ARM processor performs preamble acquisition and a soft L-SIG gate and transfers the original IQ of each accepted packet to the host, which applies the emulated channel, nonlinear residual and AWGN once, followed by synchronization, CFO correction and the $64$-point FFT. The resulting frequency-domain packet observations form a common input to the receiver-comparison backend, as illustrated in Fig.~\ref{fig:system_architecture}. This partition allows the proposed adaptive receiver to be evaluated using standard WiFi transmissions without altering the RF waveform or the synchronization frontend.
The host backend processes each received packet using the three compared receiver algorithms.  The transmitted DATA symbols and decoded payload validity are accessed only for performance evaluation.

\subsubsection{Host Application}
The software implementation separates packet acquisition from adaptive receiver processing, and provides the user interface for the experimental proof-of-concept. A radio process interfaces with the SDR-side receiver, receives the IQ of accepted packets, and performs the host-side impairment emulation, synchronization and FFT. The resulting packet representation is passed to backend workers implementing the three receiver branches. In particular, the BONG and one-step SGD branches execute independently, allowing their adaptation and inference latencies to be recorded without coupling their parameter states. Packet-level outputs from the receiver workers, including decoding outcomes, error statistics, and processing times, are collected by the host application and exposed to a separate display process. This software partition keeps the monitoring interface outside the receiver processing path and enables the communication and computational behavior of the adaptive branches to be inspected during both live operation and recorded-data replay.

\begin{figure*}[t]
    \centering
    \includegraphics[width=.98\linewidth]{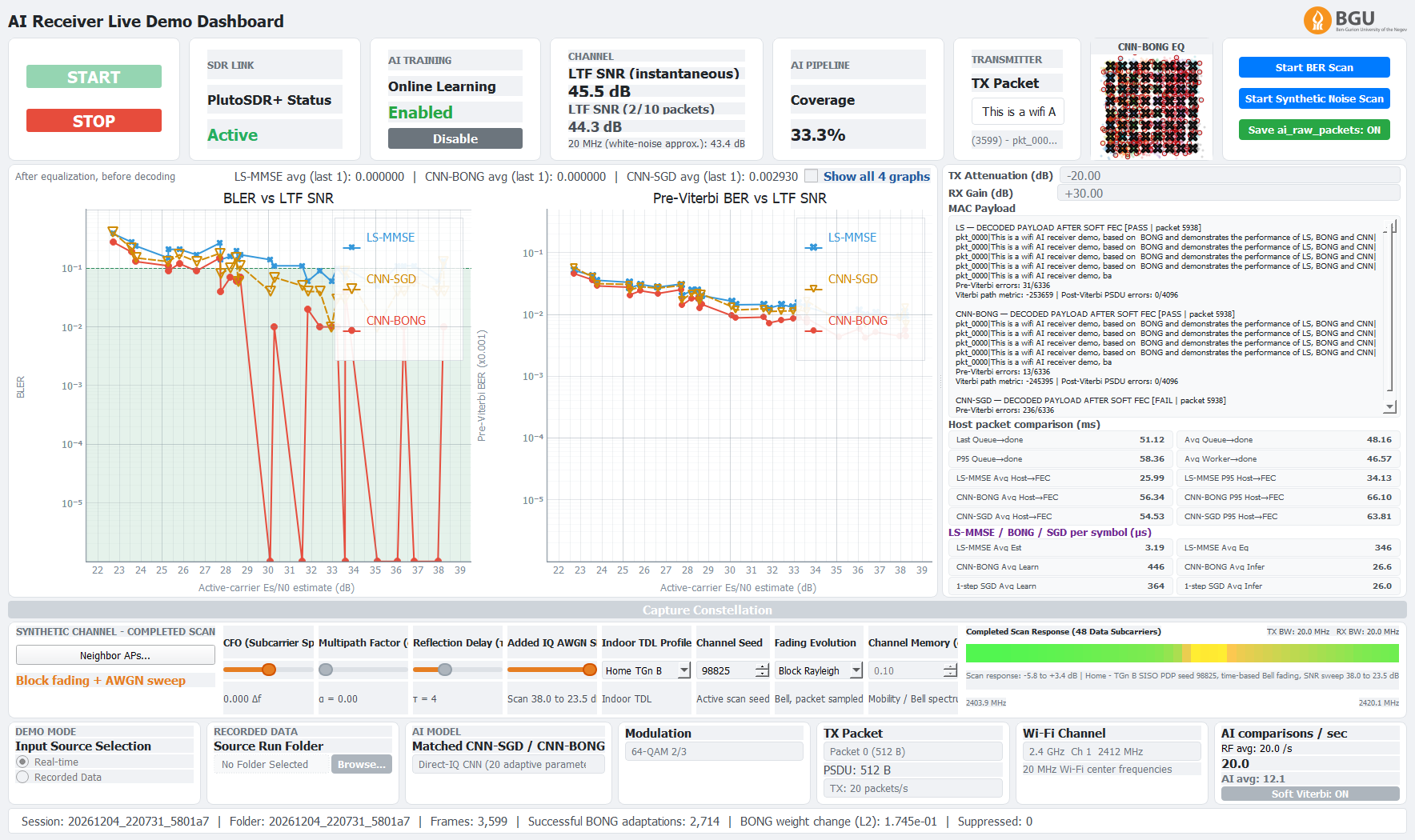}
    \caption{Host application and monitoring dashboard used in the
    proof-of-concept. The interface displays receiver performance,
    channel conditions, adaptation state, and runtime measurements, and
    supports controlled experiments and replay of recorded receptions.{ Shown: the completed 64-QAM rate-2/3 sweep of seed $98825$.}}
    \label{fig:demo_gui}
\end{figure*}

The experiments are monitored in the host application using the graphical interface shown in Fig.~\ref{fig:demo_gui}. The dashboard reports the operating state of the SDR and receiver, packet and decoding statistics, measured \ac{snr}, and the performance of the three comparison branches. In particular, it displays error rates before and after channel decoding, allowing the contribution of equalization to be distinguished from the coding gain. The interface also supports constellation inspection at different stages of receiver processing, providing a direct visualization of the corrections produced by the adaptive receiver relative to conventional equalization.
Beyond visualization, the host application serves as an experimental instrument for controlling and recording the proof-of-concept. It supports replay of previously acquired receptions and controlled injection of channel impairments, enabling the receiver branches to be evaluated on identical packet observations. The dashboard additionally records the computational cost of the adaptive receiver, including inference and online-learning times, which are used in the runtime evaluation reported in the following subsection.

\subsection{Experimental Results}
\label{ssec:results}

\subsubsection{Experimental Configuration and  Metrics}
We evaluate the proposed receiver over a loopback SDR link under controlled time-varying channel conditions. The received waveform is subjected to an emulated residential non-line-of-sight IEEE 802.11n TGn-B Rayleigh-fading multipath channel, a memory-polynomial nonlinear residual, and \ac{awgn} before host-side synchronization and FFT processing. {The \ac{awgn} level sweeps the operating \ac{snr}, and the same impaired packet feeds all three branches, ensuring} that the LS, one-step SGD, and BONG branches are evaluated on identical packet observations. The complete experimental configuration is summarized in Table~\ref{tab:ng_settings}.  The completed sweep comprises {$20$} acquisitions, corresponding to five independent seeds for each modulation, {$476$} \ac{snr} operating points, and {$47{,}600$} selected packet observations. All branches use the same weighted-soft L-SIG decoder and the same {soft-input} DATA Viterbi decoder. {Header failures count as packet failures. LS-MMSE decodes L-SIG with its averaged-LTF estimate and both CNN branches with the six-tap LTF estimate; across all RF slots, LS-MMSE/CNN-SGD/CNN-BONG recorded $350/250/250$ BPSK, $97/69/69$ QPSK, $13/8/8$ 16-QAM and $0/0/0$ 64-QAM L-SIG failures. Part of the PSK gain over LS-MMSE therefore stems from header decoding, whereas the CNN-BONG versus CNN-SGD comparison is unaffected because both use the same header path.}

\begin{table}[t]
\centering
\footnotesize
\setlength{\tabcolsep}{3pt}
\caption{Configuration of the experimental test.}
\label{tab:ng_settings}
\begin{tabular}{@{}>{\raggedright\arraybackslash}p{.27\columnwidth}
                    >{\raggedright\arraybackslash}p{.69\columnwidth}@{}}
\toprule
Quantity & Setting\\
\midrule
RF connection & Cable loopback; external attenuation unrecorded\\
Carrier / sample rate & $2.412$ GHz / $20$ MS/s\\
Packet / offered rate & {$512$-byte PSDU / $6/12/10/20$ packets/s}\\
Modulation / coding & BPSK, QPSK, 16-QAM / rate $1/2${; 64-QAM / rate $2/3$}\\
DATA symbols / PPDU airtime & {$172/86/43/22$ symbols; $708/364/192/108\,\mu$s}\\
Channel profile & {TGn-B residential NLOS, SISO}; nominal $15$ ns RMS, $80$ ns maximum delay\\
Channel evolution & {One block per packet; Rayleigh taps with physical-time Bell-spectrum evolution}\\
Nonlinear residual & $8\%$ requested EVM; $0.5^\circ$ coefficient phase; memory $2$ samples\\
Header policy & {A branch's header failure counts as its packet failure}\\
Host & Windows 11; Intel Core Ultra 7 255H\\
\bottomrule
\end{tabular}
\par\smallskip
{\scriptsize PSDU: physical-layer service data unit; PPDU:
physical-layer protocol data unit; EVM: error vector magnitude.
PPDU airtime includes STF, LTF, L-SIG, DATA, and the DATA cyclic prefixes, but excludes MAC contention and interframe spacing.}
\end{table}

The reported \ac{snr} is estimated independently for each packet from the two received \ac{ltf} repetitions. 
Our primary reliability metric is RF-slot \ac{bler}. The sweep contains {$47{,}617$} such opportunities, including {$17$} slots for which no FEC result was produced; missing results are counted as failures. Pre-Viterbi coded-bit \ac{ber} is evaluated using the $100$ selected packets at each operating point. Consistency checks of the saved transport and point clocks passed. 
%
%
This setup provides a controlled comparison in which the three receiver branches process the same received packets and differ only in their equalization and adaptation mechanisms. The use of RF-slot BLER, including missing decoding outcomes as failures, further provides a conservative end-to-end reliability measure, while the common SNR estimation convention ensures that all reported gains are evaluated on the same scale.

\begin{figure*}
\centering
\includegraphics[width=0.75\linewidth]{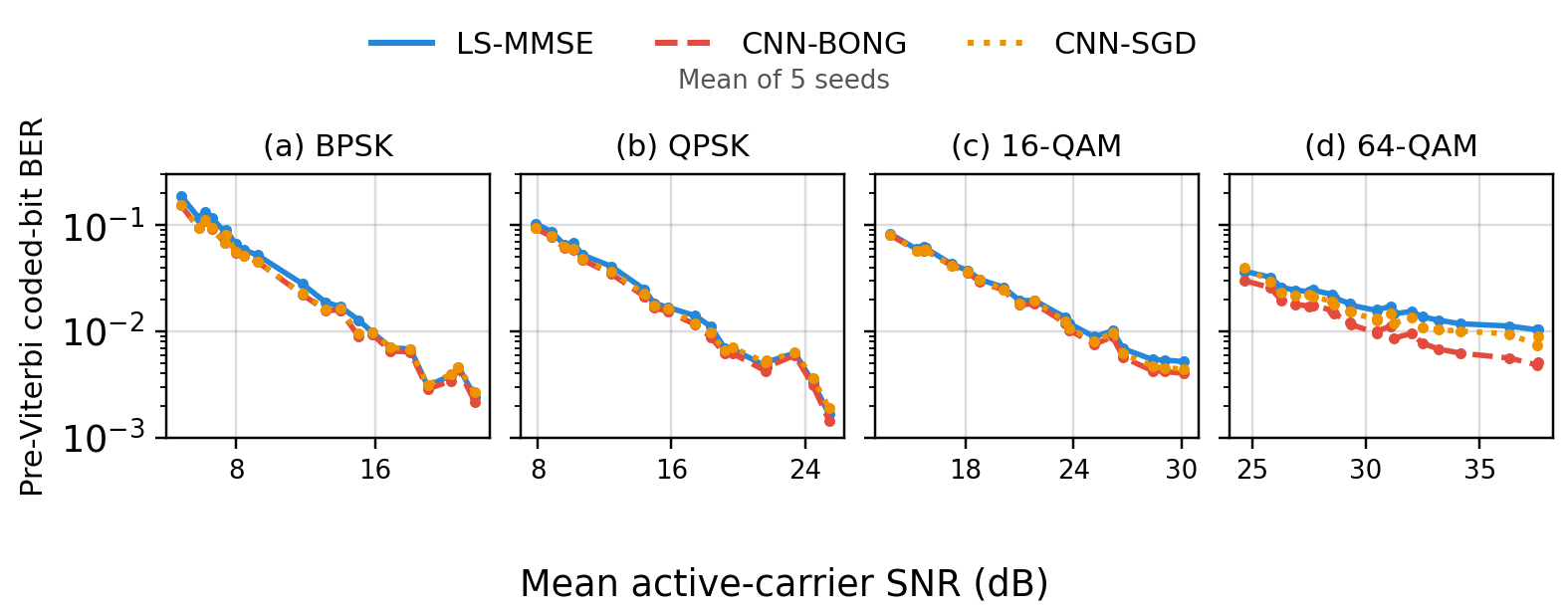}
\caption{Coded-bit \ac{ber} versus \ac{snr}.}
\label{fig:ng_ber}
\end{figure*}

\begin{figure*}
\centering
\includegraphics[width=0.75\linewidth]{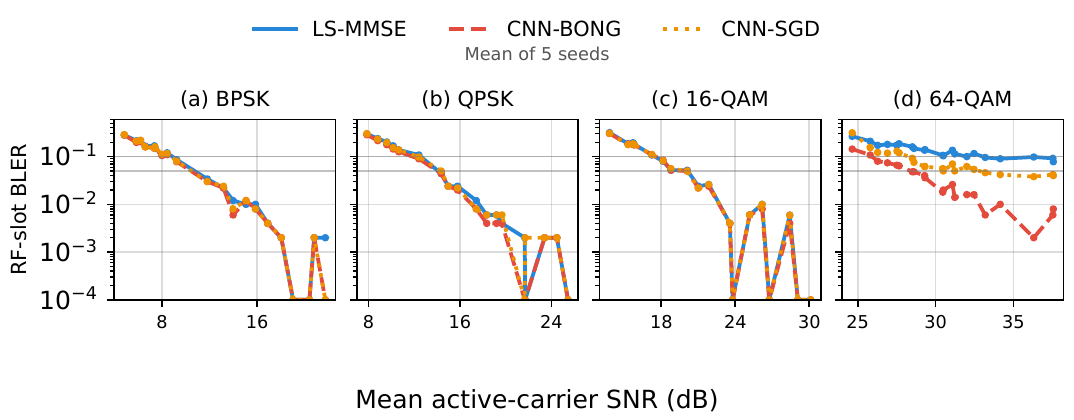}
\caption{BLER  versus \ac{snr}.  Horizontal lines mark the $5\%$ and $10\%$ targets.}
\label{fig:ng_bler}
\end{figure*}

\subsubsection{Communication Performance}
Figs.~\ref{fig:ng_ber}--\ref{fig:ng_bler} report the resulting \ac{ber} and \ac{bler} values of the compared receivers for all considered constellations. 
The results in Figs.~\ref{fig:ng_ber}--\ref{fig:ng_bler} demonstrate a {large advantage of adaptive processing over LS-MMSE for 64-QAM and less substantial advantage for the lower-order modulations}, while the relative behavior of BONG and one-step SGD depends on the modulation order. 

\begin{table}[t]
\centering
\footnotesize
\setlength{\tabcolsep}{3pt}
\caption{SNR gains of CNN-BONG at fixed RF-slot BLER.}
\label{tab:ng_thresholds}
\begin{tabular}{llrr}
\toprule
Mode & BLER &
\shortstack{vs. LS (dB)\\paired seeds} &
\shortstack{vs. SGD (dB)\\paired seeds}\\
\midrule
BPSK & 5\% & {+0.358 (5/5)} & {+0.260 (5/5)}\\
BPSK & 10\% & {+0.092 (5/5)} & {+0.166 (5/5)}\\
QPSK & 5\% & {+0.185 (5/5)} & {+0.074 (5/5)}\\
QPSK & 10\% & {+0.166 (5/5)} & {+0.156 (5/5)}\\
16-QAM & 5\% & {+0.144 (5/5)} & {$-$0.038 (5/5)}\\
16-QAM & 10\% & {$-$0.009 (5/5)} & {$-$0.029 (5/5)}\\
{64-QAM} & {5\%} & {-- (1/5)} & {+3.820 (5/5)}\\
{64-QAM} & {10\%} & {+6.333 (5/5)} & {+1.502 (5/5)}\\
\bottomrule
\end{tabular}
\par\smallskip
{\scriptsize Positive gain favors BONG.  {Entries are means of paired per-seed threshold differences against LS-MMSE and CNN-SGD; counts give resolved seed pairs. LS-MMSE reaches $5\%$ 64-QAM BLER in one seed only, so no mean is reported (--).}}
\end{table}

To highlight the differences between the compared algorithms, we also report the differences in SNR thresholds at fixed BLER targets in Table~\ref{tab:ng_thresholds}.  For every seed and receiver, the BLER observations are fit by a nondecreasing isotonic curve as SNR decreases, and each target crossing is linearly interpolated within its measured-SNR bracket without extrapolation; means are reported only when all five seeds resolve the crossing. Table~\ref{tab:ng_thresholds} reports paired per-seed differences between these thresholds. The corresponding absolute thresholds are reported in Table~\ref{tab:ng_qam16}. 
These results show that  the strongest Bayesian advantage is observed for {64-QAM}. {At $10\%$ RF-slot BLER, CNN-BONG improves over CNN-SGD by $1.502$~dB and over LS-MMSE by $6.333$~dB, and it has the lower threshold in all five seeds against both references. At $5\%$ BLER, its mean gain over CNN-SGD is $3.820$~dB, while LS-MMSE resolves this target in only one seed.} 
For the lower-order modulations, the differences between the three receivers are small. {At $10\%$ BLER, the CNN-BONG gains relative to CNN-SGD are $+0.166$, $+0.156$ and $-0.029$~dB for BPSK, QPSK and 16-QAM, and relative to LS-MMSE $+0.092$, $+0.166$ and $-0.009$~dB. }

\begin{table}[t]
\centering
\footnotesize
\setlength{\tabcolsep}{3pt}
\caption{SNR thresholds (dB).}
\label{tab:ng_qam16}
\begin{tabular}{lrrr}
\toprule
BLER & LS{-MMSE} & BONG & One-step SGD\\
\midrule
{BPSK 5\%} & {$10.990\pm0.438$} & {$10.632\pm0.825$} & {$10.892\pm0.608$}\\
{BPSK 10\%} & {$8.467\pm0.556$} & {$8.375\pm0.589$} & {$8.541\pm0.534$}\\
{QPSK 5\%} & {$13.470\pm0.809$} & {$13.285\pm0.664$} & {$13.360\pm0.710$}\\
{QPSK 10\%} & {$11.895\pm0.708$} & {$11.730\pm0.684$} & {$11.886\pm0.713$}\\ {16-QAM 5\%} & {$19.209\pm0.982$} & {$19.065\pm0.827$} & {$19.026\pm0.852$}\\ {16-QAM 10\%} & {$17.455\pm0.776$} & {$17.464\pm0.918$} & {$17.436\pm0.788$}\\ {64-QAM 5\%} & {-- (1/5)} & {$28.107\pm0.748$} & {$31.927\pm1.316$}\\ {64-QAM 10\%} & {$32.434\pm2.883$} & {$26.101\pm0.935$} & {$27.603\pm0.724$}\\
\bottomrule
\end{tabular}
\par\smallskip
{\scriptsize Entries are means $\pm$ sample standard deviations across
the same five seeds. Lower SNR is better.
The $5\%$ fitted thresholds are particularly sensitive to finite-sample
plateaus.{ LS-MMSE resolves the 64-QAM $5\%$ target in one seed only.}}
\end{table}

 \subsubsection{{Paired Operating-Point Outcomes}} 
 
 To examine {the gains at individual operating points}, we consider the common working region in which all three measured receiver BLER values are at most $20\%$. The first part of Table~\ref{tab:ng_working} reports pointwise BONG outcomes relative to LS and to the deployed SGD branch. {A win (loss) denotes fewer (more) BONG packet failures at the same operating point. For BPSK, BONG wins/ties/loses against LS-MMSE at $34/63/6$ of the $103$ operating points, and against CNN-SGD at $28/68/7$. For QPSK, the counts over $97$ points are $32/62/3$ and $28/67/2$; for 16-QAM, over $90$ points, $18/66/6$ and $12/74/4$; and for 64-QAM, over $114$ points, $113/1/0$ and $105/8/1$.}

\begin{table}[t]
\centering
\footnotesize
\setlength{\tabcolsep}{3pt}
\caption{Paired outcomes in the common working region: all three
measured BLER values are at most $20\%$.}
\label{tab:ng_working}
\begin{tabular}{lrrr}
\toprule
Mode & \shortstack{SNR\\points} &
\shortstack{vs. LS\\win/tie/loss} &
\shortstack{vs. SGD\\win/tie/loss}\\
\midrule
{BPSK} & {103} & {34/63/6} & {28/68/7}\\
{QPSK} & {97} & {32/62/3} & {28/67/2}\\
{16-QAM} & {90} & {18/66/6} & {12/74/4}\\ {64-QAM} & {114} & {113/1/0} & {105/8/1}\\
\midrule
{Mode} & {RF slots} & {LS-MMSE / SGD} & {BONG}\\
\midrule
{BPSK} & {10300} & {596 / 582} & {554}\\
{QPSK} & {9702} & {474 / 455} & {420}\\
{16-QAM} & {9007} & {426 / 422} & {413}\\
{64-QAM} & {11402} & {1301 / 688} & {292}\\
\bottomrule
\end{tabular}
\par\smallskip
{\scriptsize {The upper panel gives pointwise BONG outcomes; the lower panel counts RF-slot failures (including header failures and missing results)  over the same operating points.}}
\end{table}

In the lower panel of Table~\ref{tab:ng_working}, CNN-BONG has the fewest failures for every modulation: $554$ versus $582$ (CNN-SGD) and $596$ (LS-MMSE) for BPSK, $420/455/474$ for QPSK, $413/422/426$ for 16-QAM, and $292/688/1301$ for 64-QAM. Only the 64-QAM reduction is large; for the lower-order modulations, CNN-BONG has $2$--$11\%$ fewer failures than either reference. Moreover, pointwise reversals relative to either reference remain possible; a positive average gain does not imply uniform nondegradation.
{Since one-step SGD performance depends on its step size, we note that the CNN-SGD steps ($0.01$ for PSK and $3\times10^{-5}$ for QAM) were fixed before the sweep and were not tuned on the evaluation seeds. A learning-rate selection study was not repeated for the present architecture, so a better-tuned SGD baseline cannot be excluded.}

%



\subsubsection{Computational Cost and Runtime Behavior}
Finally, we evaluate the processing cost of the three receiver branches. Table~\ref{tab:ng_packet_timing} reports complete host branch latency, measured from the common host ingest event to completion of the corresponding FEC result. Table~\ref{tab:ng_timing} separately reports representative per-DATA-symbol stage timings.
{Per packet, CNN-BONG and CNN-SGD take $2.2$--$4.3$ times as long as LS-MMSE (Table~\ref{tab:ng_packet_timing}); per DATA symbol, BONG learning costs about $1.2$ times SGD learning, and both rise for the larger QAM heads.}
The offered packet intervals are $166.7$, $83.3$, $100$ and $50$~ms at {$6$, $12$, $10$ and $20$ packets/s for BPSK, QPSK, 16-QAM and 64-QAM}. A 95th-percentile branch latency above {the} interval does not, by itself, imply instability because packet processing is buffered and the workers may overlap in time. {In all $20$ acquisitions, the processed rate matched the offered rate, the 95th-percentile queue wait remained below $21$~ms without a growth trend, and the 95th-percentile pipeline latency was $86$--$89$, $95$--$98$, $118$--$121$ and $215$--$222$~ms for 64-QAM, 16-QAM, QPSK and BPSK, respectively.} 

\begin{table}[t]
\centering
\footnotesize
\setlength{\tabcolsep}{3pt}
\caption{Host packet processing time (ms): mean / 95th percentile.}
\label{tab:ng_packet_timing}
\begin{tabular}{lrrr}
\toprule
Mode & LS{-MMSE} & BONG & One-step SGD\\
\midrule
{BPSK} & {30.76 / 47.47} & {130.67 / 168.69} & {126.64 / 158.18}\\
{QPSK} & {24.26 / 37.73} & {65.69 / 81.88} & {62.88 / 79.35}\\
{16-QAM} & {18.02 / 25.73} & {57.22 / 69.98} & {54.27 / 65.51}\\ {64-QAM} & {24.64 / 34.13} & {55.39 / 71.36} & {53.32 / 69.63}\\
\bottomrule
\end{tabular}
\par\smallskip
{\scriptsize Each branch is timed from the same host ingest to 
FEC completion{, including the packet-end stage}. {Means average the five seeds equally over the operating points at which all three receivers have at most $10\%$ BLER; the p95 is the largest per-point 95th percentile.}}
\end{table}

\begin{table}[!t]
\centering
\footnotesize
\setlength{\tabcolsep}{1.9pt}
\caption{Host per-DATA-symbol timing ($\mu$s) at scan end.}
\label{tab:ng_timing}
\begin{tabular}{lrrrr}
\toprule
Stage & BPSK & QPSK & 16-QAM & {64-QAM}\\
\midrule
{LS estimate} & {0.4--7.6} & {0.7--1.9} & {1.3--1.5} & {3.1--3.3}\\
{LS equalize} & {98.2--117.1} & {152.2--207.5} & {148.4--192.6} & {231.0--517.2}\\
{BONG learn} & {161.5--171.3} & {163.4--173.3} & {474.6--487.9} & {421.3--437.3}\\
{BONG infer} & {7.7--8.0} & {7.9--8.1} & {10.2--10.7} & {25.9--26.5}\\
{SGD learn} & {141.1--144.7} & {133.3--140.3} & {399.3--407.5} & {360.6--382.0}\\
{SGD infer} & {7.7--8.2} & {7.6--7.9} & {10.1--10.2} & {24.9--26.5}\\
\bottomrule
\end{tabular}
\par\smallskip
{\scriptsize Ranges span five final per-run means. Adaptive learning
includes packet setup and header bookkeeping; LS estimation is amortized over DATA symbols. Stage timings are not additive;
Table~\ref{tab:ng_packet_timing} reports complete host branch latency.{ The packet-end stage runs once per packet and is excluded here; it costs $4.1$--$4.9$, $2.9$--$3.7$, $3.1$--$3.4$ and $9.3$--$10.5$~ms per packet for BPSK, QPSK, 16-QAM and 64-QAM across the three branches.}}
\end{table}

These measurements show that the Bayesian update introduces additional adaptation cost relative to one-step SGD, but leaves inference essentially unchanged and remains practical in the host-assisted implementation. Under the tested traffic load, the receiver operates with bounded observed buffering while continuously adapting its parameters, demonstrating that the proposed learning rule can be integrated into a working communication system rather than evaluated only offline.  

\section{Conclusion}
\label{sec:conclusion}

This work demonstrated a real-time self-adaptive deep WiFi receiver that combines protocol-aware neural equalization with single-step Bayesian online learning. The proposed architecture exploits the LTF and pilot symbols available in standard IEEE 802.11g packets to {adapt} a low-dimensional packet-level filter and a lightweight residual CNN, while an online learning algorithm that is based on Bayesian modelling of the trainable parameters keeps the adaptation complexity scalable. A host-assisted SDR proof-of-concept showed that the resulting receiver can continuously adapt under realistic communication conditions, reducing the $10\%$-BLER SNR threshold of 64-QAM by $6.33$~dB relative to LS-MMSE and by $1.50$~dB relative to one-step SGD, with gains below $0.2$~dB for BPSK and QPSK and parity for 16-QAM. {The benefit of online learning thus grows with constellation density: for BPSK the analytical LTF equalizer already captures what is recoverable, whereas for 64-QAM the learned correction of the residual distortion dominates.} These results support Bayesian streaming adaptation as a practical approach for continuously adaptive AI-aided wireless receivers. 
 
\bibliographystyle{IEEEtran}
\bibliography{IEEEabrv,refs}

\end{document}